\documentclass[twocolumn,prb]{revtex4-2}

\usepackage{amsmath,amssymb} 
\usepackage{amsmath} 
\usepackage{amsfonts} 
\usepackage{bm} 
\usepackage[colorlinks=true,citecolor=blue,linkcolor=blue,filecolor=blue,urlcolor=blue]{hyperref} 
\usepackage[pdftex]{graphicx} 
\usepackage{braket} 

\begin{document}

\title{Full diagonalization scheme for correlated quantum systems based on cluster-projected matrix product state with tree network}

\author{Hidehiro Saito}
\email{saito-hidehiro722@g.ecc.u-tokyo.ac.jp}
\author{Chisa Hotta}
\email{chisa@phys.c.u-tokyo.ac.jp}
\affiliation{Department of Basic Science, University of Tokyo, Meguro-ku, Tokyo 153-8902, Japan}
\date{\today}

\begin{abstract}
We develop a scheme for approximate full-spectrum diagonalization of quantum many-body Hamiltonians on $N$-site systems 
with local Hilbert-space dimension $d$, based on cluster-projected matrix product states (CPMPS) arranged 
in a tree tensor network. 
The Hilbert space is grown hierarchically by adding one site at a time and progressively partitioned into branches. 
At each branching step, eigenstates with nearby energies are preferentially grouped into the same branch, 
as they are expected to be more strongly mixed by newly introduced local interactions. 
This branching scheme keeps the dimension of each subspace bounded by a prescribed bond dimension $D$, 
limiting each subsequent diagonalization to matrices of dimension at most $dD$. 
The resulting memory and computational costs scale as $O(NdD^2)$ and $O(d^N D^2)$, substantially reducing 
those of conventional dense diagonalization, $O(d^{2N})$ and $O(d^{3N})$. 
We demonstrate the method for a 30-site spin-$1/2$ Heisenberg chain, with a Hilbert-space dimension of $2^{30}\approx 10^9$. 
Through a controlled scaling analysis in $\log D$, we obtain the full profile of the many-body density of states and access real-time dynamics at arbitrarily long times, enabling us to characterize the underlying spectral correlations. 
\end{abstract}

\maketitle

{\it Introduction.} 
Exact diagonalization (ED) is a fundamental numerical tool for solving large-scale eigenvalue problems across 
a broad range of scientific fields~\cite{Weie}. 
In quantum many-body physics, it provides direct access to the energy eigenvalues and eigenstates of 
finite-size systems~\cite{Bonner1964,Lin1990}, 
whose Hamiltonian matrices generally grow exponentially with the system size $N$. In practice, 
however, one often needs only a small number of target eigenstates or finite-temperature properties. 
A variety of methods have therefore been developed to access selected eigenstates and characterize finite-temperature behavior, including Lanczos \cite{Lanczos1950,Lauchli2019,Wietek2024} and other Krylov-subspace methods, 
the density matrix renormalization group (DMRG) \cite{White1992,White1993}, and quantum Monte Carlo \cite{Sandvik1991,Sandvik2010}. 
By contrast, computing the full set of eigenstates has traditionally offered limited practical 
advantages relative to its prohibitive computational cost, growing exponentially with the system size $N$. 
\par
Recently, however, interest in the full many-body spectrum has been growing, 
driven by the recognition that fundamental properties of quantum many-body systems, 
particularly their long-time dynamics, are closely tied to the entire structure of their eigenstates. 
For example, the question of whether a system thermalizes or remains localized is intimately 
related to the eigenstate thermalization hypothesis (ETH) and many-body localization (MBL) \cite{Pal2010,Luitz2015}, respectively. Understanding the transition between these behaviors therefore calls for a comprehensive 
characterization of the many-body spectrum, rather than access to only a few selected eigenstates \cite{Sierant2025}. 
\par
Tensor-network approaches to full-spectrum calculations have also been explored~\cite{Chandran2015,Friesdorf2015,Khemani2016,Pollmann2016-2,Pekker2017,Wahl2017}. However, these approaches use tensors with relatively small bond dimensions, 
e.g. up to $D=256$ in Ref.~\cite{Wahl2017}, limit their applicability primarily to MBL Hamiltonians, 
for which all eigenstates obey an area-law entanglement scaling. 
The DMRG-X algorithm can more precisely access a few hundred excited states~\cite{Khemani2016} while not the full spectrum, 
and the shift-invert ED providing the energy-resolved physical properties has a size limit of $N \lesssim 22$~\cite{Luitz2015}. 
\par
Here, we introduce a scheme that substantially reduces the computational time and memory requirements of approximate full diagonalization. 
We partition the full Hilbert space into restricted subspaces 
in an iterative manner by increasing the system size using the tensor network, 
which efficiently selects the optimal subspace to diagonalize the Hamiltonian projected onto it. 
The subspaces are branched into sectors that are energetically close to each other, 
while keeping their dimensions within an affordable size. 
We demonstrate the capability of this approach for a 30-site spin-$1/2$ Heisenberg antiferromagnetic chain, 
and disclose the whole profile of the density of states (DOS) for a Hilbert space of dimension $2^N \approx 10^9$. 
The accuracy of the results is examined by the thermodynamic properties in comparison with those from other methods 
to within a few percent, and the real-time dynamics reach the timescale of $10^{10}$, far beyond the Heisenberg time, 
where the spectral form factor captures the dip-to-plateau structure that characterizes the model. 
\par
\begin{figure}
    \centering
    \includegraphics[width=8.5cm]{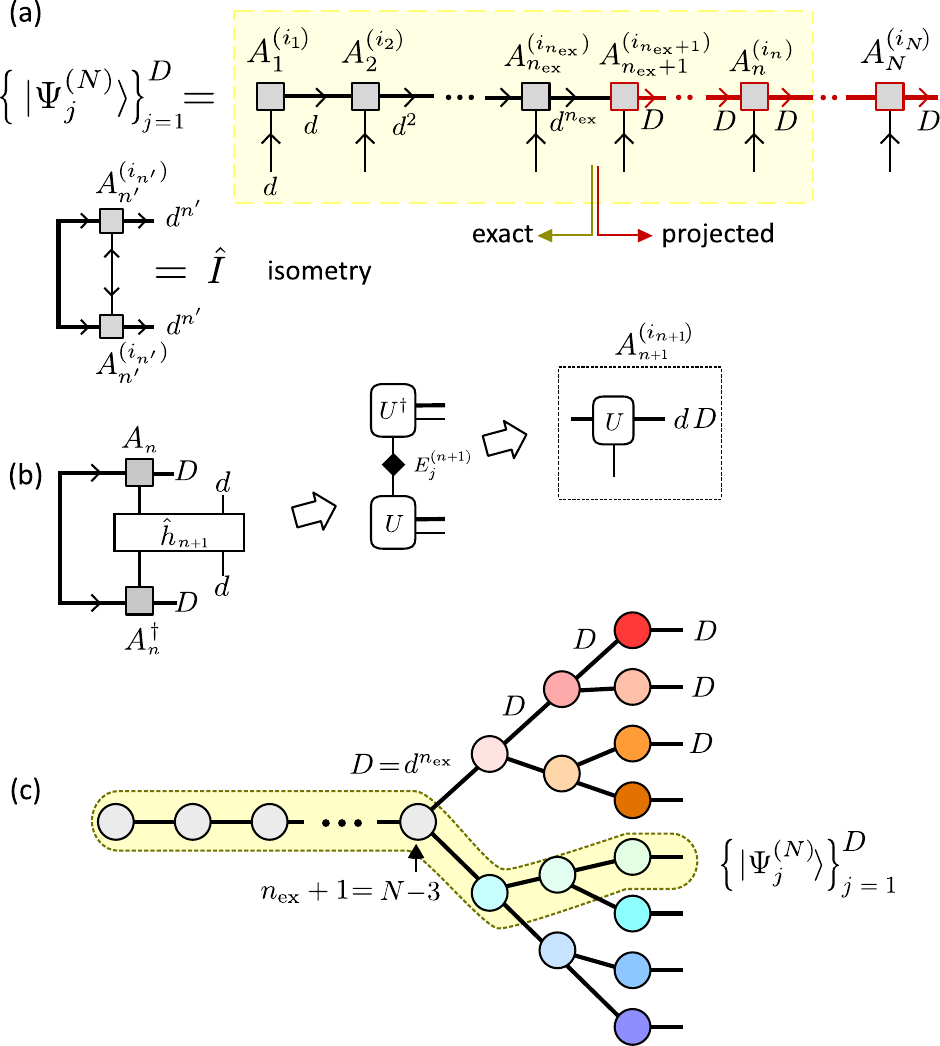}
    \caption{
        (a) CPMPS representation of $D$ different eigenstates $\{|\Psi_j^{(N)}\rangle\}$. 
         $A_\ell^{(i_\ell)}$ denotes the tensor at physical site $\ell$, where $i_\ell=1,\cdots, d$ 
          represents the vertical leg: for $\ell\leq n_{\rm ex}$, it has $d^{\ell-1}\times d\times d^{\ell}$, 
          and for $\ell\geq n_{\rm ex}+1$, $D\times d\times D$. 
         The area enclosed in yellow is a set ($\min(d^n,D)$) of eigenstates of the $n$-site subsystem, which is exact if $n\leq n_{\rm ex}$. 
         The bottom-left panel illustrates the isometric structure, which holds for an arbitrary CPMPS 
         block $[1:n']$ cut out from the left. 
        (b) Iterative diagonalization step upon adding site $n+1$ to the $n$-site system. 
            For $n\leq n_{\rm ex}$, the full Hilbert space is constructed iteratively by this procedure. 
            At $n=n_{\rm ex}+1$ and beyond, branching is introduced to reduce the enlarged bond dimension. 
        (c) Tree-network structure representing the approximate full set of $d^N$ eigenstates of the $N$-site Hamiltonian. 
          Each branch (e.g., the shaded region) has the CPMPS structure shown in (a). 
          Here, we illustrate branching for $d=2$, where the bond dimension before projection is $Dd$. 
          Dividing this space into $d$ branches at each step keeps the bond dimension of each branch fixed at $D$. 
 }
    \label{f1}
\end{figure}

\begin{figure*}[t]
    \centering
    \includegraphics[width=18cm]{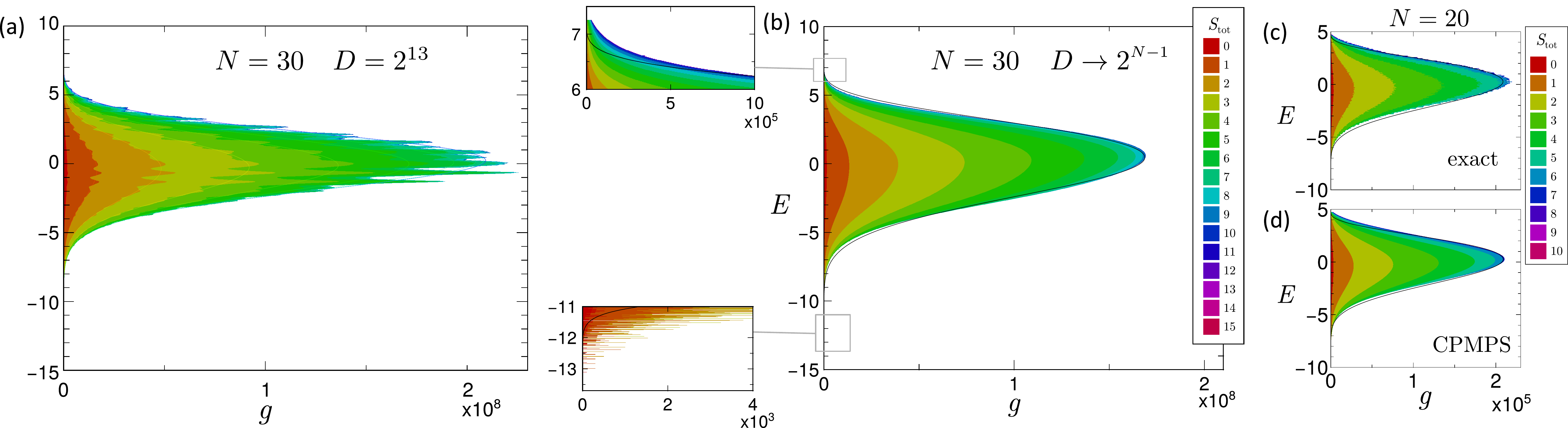}
    \caption{
       Density of states $g(E)$ of the quantum spin-1/2 Heisenberg antiferromagnetic chain obtained by CPMPS, 
       where the discreteness of $E$ is set to $\Delta E=0.01$ for (a)(b)(d) and $\Delta E=0.05$ for (c). 
       (a) $N=30$ with $D=2^{13}$, branching from site 14. 
        Solid lines for different $S_{\rm tot}$ are the results of the kernel ridge regression. 
       (b) $N=30$ results using CPMPS after extrapolating with $D$.
           The inset shows the magnified plots at low- and high-energy parts. 
       (c) $N=20$ exact solution. 
       (d) $N=20$ results using CPMPS after extrapolating with $D$.
 In all plots, $g(E,S_{\text{tot}})$ with different $S_{\text{tot}}$ are represented by different colors, and the total density of states  $g(E) = \sum_{S_{\text{tot}}=0}^{15}g(E,S_{\text{tot}})$ is shown as their cumulative distribution. 
 The black lines in (b)(c)(d) show the function $g=C(E-E_{\text{min}})^{\alpha N} (E_{\text{max}}-E)^{\beta N}$ with $\alpha=2\beta=0.286$.
 }
    \label{f3}
\end{figure*}

{\it Cluster-projected MPS with tree network.} 
We consider a quantum many-body Hamiltonian on an $N$-site cluster,
$\hat{\cal H}_N=\sum_\ell \hat h_\ell$, 
where each local operator $\hat h_\ell$ acts on at most a few sites. 
Each site has $d$ local degrees of freedom described by a computational basis $\{|i\rangle\}_{i=1}^d$. 
As a first step, we consider a subsystem of $n$ sites ($<N$), described by 
$\hat{\cal H}_{n}$.
Suppose that we obtain $D$ eigenstates, $\{|\psi_{j}^{(n)}\rangle\}_{j=1}^D$, 
represented by the yellow-shaded part of the cluster-projected MPS (CPMPS) in Fig.~\ref{f1}(a). 
In this representation, the matrix 
$V_{\boldsymbol{i}j}=\langle \boldsymbol{i}|\psi_{j}^{(n)}\rangle$, 
where $|\boldsymbol{i}\rangle=|i_1,i_2,\cdots,i_{n}\rangle$, 
satisfies the isometry condition $V^\dagger V=I$. 
This property holds for an arbitrary leftmost MPS block $[1:n']$ in the CPMPS construction. 
Thus, $V$ defines an orthonormal basis for a $D$-dimensional subspace of the full $d^{n'}$ computational space, 
and gives the projection operator $P=VV^\dagger$. 
\par
When one more site is added, the Hamiltonian becomes 
$\hat{\cal H}_{n+1}=\hat{\cal H}_{n}+\hat h_{n+1}$, 
where $\hat h_n$ contains the terms involving site $n$. 
The enlarged Hilbert space is spanned by 
$\{|\psi_{j}^{(n)}\rangle\}\otimes\{|i_{n+1}\rangle\}$ and has dimension $Dd$. 
Because of the isometry of the left MPS block, contractions involving sites not acted on by $\hat h_{n+1}$ reduce to identity operators, allowing its matrix elements to be evaluated efficiently. 
We then diagonalize the Hamiltonian projected within that $Dd$-dimensional space, 
$\hat{\cal H}'_{n+1}=(P\hat{\cal H}_{n}P)\otimes I_d+ (P\otimes I_d) \hat h_{n+1} (P\otimes I_d)$ 
as shown in Fig.~\ref{f1}(b). 
For $D=d^{n}$, the projection is exact and $\hat{\cal H}'_{n+1}=\hat{\cal H}_{n+1}$. 
As $n$ increases, however, retaining all $d^{n}$ states becomes prohibitive, 
making the reduction to $D\ll d^{n}$ essential. 
We thus set $D$ as {\it a control parameter of the approximation}. 
Up to the subsystem size of $n\le n_{\rm ex}=\textrm{log}_dD$, 
we perform a full ED according to the above mentioned process by replacing $D$ to $d^{n}$, 
and when $n>n_{\rm ex}$, we branch the Hilbert space into $D$ dimensional subspaces. 
\par
Figure~\ref{f1}(c) illustrates the tensor-network structure for $d=2$, 
where the branches collectively represent the $2^N$ eigenstates of the Hamiltonian $\hat{\cal H}'_N$ projected onto that subspace. Each branch at the right end contains $D$ eigenstates and, when extracted, 
has the isometric structure shown in Fig.~\ref{f1}(a). 
The leftmost $n (\le n_{\rm ex})$ sites store all $2^{n}$ eigenstates obtained by full ED, 
and at $n>n_{\rm ex}$, adding one site enlarge the space to $2D$, which is divided into two branches after the diagonalization, 
nominally retaining $D$ eigenstates in each. 
At subsequent steps, only a $2D$-dimensional matrix needs to be diagonalized.
\par
The branching is performed by dividing the $2D$ eigenstates into lower- and upper-energy groups. 
States degenerate due to symmetries, such as total spin or total $S^z$, are kept together, 
so the actual number of states per branch may deviate slightly from $D$. 
For $d>2$, the same strategy yields $d$ branches while keeping $D$ approximately constant. 
Although other branching schemes are possible, this choice controls the computational cost and prevents 
the Hilbert-space dimension from growing exponentially along each branch. 
The isometric MPS structure makes this branching possible.
\par
The underlying idea is that the local operator $\hat h_{n+1}$ acts nontrivially only on a subsystem of order-one size 
and can efficiently mix states of the $[1:n]$ block that are close in energy, 
as expected for standard local Hamiltonians. 
In exceptional cases, nearby eigenstates may not be strongly connected by local operators, 
requiring alternative strategies for grouping the $D$ states into branches. 
Nevertheless, this heuristic selection avoids finely optimizing the retained basis among numerous possibilities 
and facilitates the full diagonalization.
\par
Our approach differs from conventional DMRG~\cite{White1992,White1993}, which uses MPS as a variational ansatz. 
In standard DMRG, the $D$ states of the left block with the largest Schmidt weights 
are retained to optimize a target ground state of $\hat{\cal H}'_n$. 
This truncation targets a single state, whereas our approach constructs a subspace 
for representing the full set of eigenstates. 

The CPMPS approach requires $O(NdD^2)$ memory and $O(d^N D^2)$ computational time
\footnote{
    The memory usage and the computational time are evaluated as follows. 
    Each CPMPS has tensors with dimension up to $d \times D \times D$.
    When we compute one branch, we only need to retain one CPMPS.
    That is why the memory usage is $O(NdD^2)$.
    As for the computational cost, if we assume $D=d^m$ with integer $m$, the branching starts at site $m+1$ and the total number of branching is $1+d+d^2+\cdots+d^{N-m}=(d^{N-m+1}-1)/(d-1)$.
    In each branching process, we diagonalize the $dD$-dimensional matrix, which costs $O(d^3D^3)$.
    By multiplying these two, the total computational cost is $O(d^{N-m}d^3D^3)=O(d^ND^2)$
}.
Different branches can also be processed in parallel, much like independent Monte Carlo simulations. 
By contrast, conventional dense diagonalization based on Householder transformations requires 
$O(d^{2N})$ memory and $O(d^{3N})$ computational operations. 
Thus, keeping $D$ controlled substantially reduces both memory usage and computational time, 
providing an exponential advantage over conventional dense diagonalization.
\par
\begin{figure}[tbp]
    \centering
    \includegraphics[width=8.5cm]{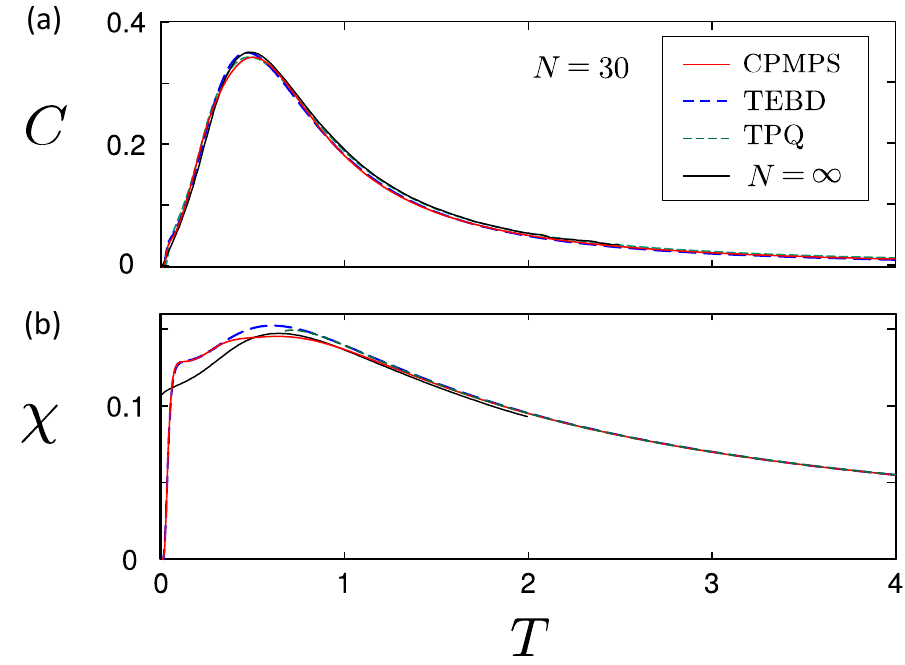}
    \caption{
        (a) Specific heat $C$ and (b) the magnetic susceptibility $\chi$ at finite temperature for 30-site spin-1/2 antiferromagnetic Heisenberg chain.
        The red line shows the result of the full ED using CPMPS with a tree network, 
        blue broken line shows the result of the same model using TEBD and purification, 
        and the green broken line shows the TPQ method. 
        The black line is the exact result in the thermodynamic limit $N\rightarrow \infty$ obtained by the Bethe ansatz and field theory, which are taken from \cite{Klumper1998} for $C$ and from \cite{Eggert1994} for $\chi$. 
 }
    \label{f4}
\end{figure}
\begin{figure*}[tbp]
    \centering
    \includegraphics[width=18cm]{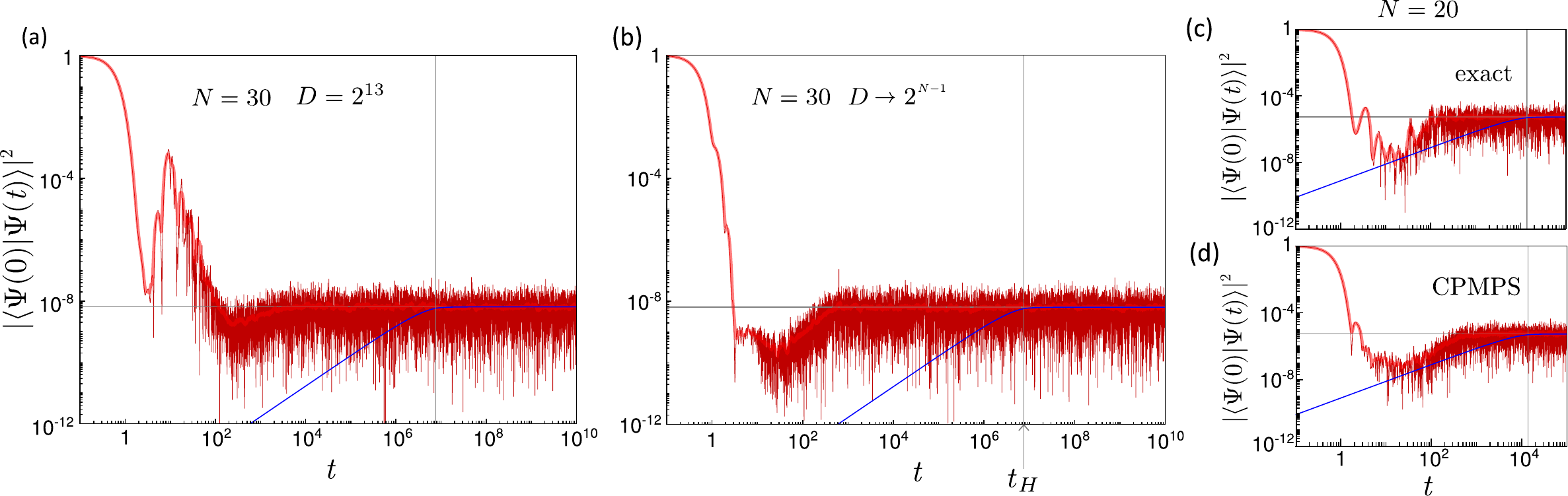}
    \caption{
        Spectral form factor (SFF) for the spin-1/2 antiferromagnetic Heisenberg chain, 
        obtained from the full set of eigenenergies.
        (a) $N=30$ with $D=2^{13}$, branching from site 14. 
        (b) $N=30$ results using CPMPS after extrapolating with $D$.
        (c) $N=20$ exact solution. 
        (d) $N=20$ results using CPMPS after extrapolating with $D$.
        The red thin line shows $|\langle \Psi(0)|\Psi(t) \rangle|^2$ for timesteps of 
        $\Delta(\log_{10} t)=0.001$ up to $t=10^{10}$ for (a)(b) and for $t=10^{5}$ for (c)(d), 
        and the red thick line shows its average over the logarithmic time window, 
        $\frac{1}{0.2t}\int_{0.9t}^{1.1t} |\langle \Psi(0)|\Psi(t') \rangle|^2dt'$.
        The blue line shows the Gaussian orthogonal ensemble (GOE) prediction, 
        ($\frac{1}{\Lambda_0}\left(2\tau-\tau\ln(2\tau+1)\right)$ for $0<\tau\leq 1$ and $\frac{1}{\Lambda_0}\left(2-\tau\ln\left(\frac{2\tau+1}{2\tau-1}\right)\right)$ for $\tau>1$ where $\tau=t/t_{\text{H}}$)\cite{Mehta1991}.
        The gray vertical and horizontal lines show the Heisenberg time $t_{\text{H}}$ and the long-time limit $1/\Lambda_0$.
}
    \label{f5}
\end{figure*}
\par
{\it Demonstration.} We demonstrate our CPMPS method with the spin-1/2 antiferromagnetic Heisenberg chain on an open boundary condition (OBC), with  $\hat{h}_\ell=\hat{\bm{S}}_{\ell-1}\cdot \hat{\bm{S}}_\ell$, 
where $\hat{\bm{S}}_\ell$ is the quantum spin-1/2 operator on site $\ell$. 
We notice here that the periodic boundary conditions can also be applied by adding the boundary term with a comparable cost. 
We perform the full ED for $D=2^9-2^{13}$ by exploiting the SU(2) symmetry to reduce the numerical cost up to 1/5. 
For $D=2^{13}$, $2^{N-13}=131,072$ branches are divided into 288 sets, and calculated each set of 
$2^{N-13}/288\approx 455$ branches, within the time cost of at most 20 hours. 
\par
The first question is whether the CPMPS provides sufficient accuracy for full-spectrum diagonalization. 
For $N=30$ and $D=2^{13}$, we obtain a ground-state energy of $E_{\rm min}=-13.11135575515889$, in excellent agreement with the DMRG result, $E_{\rm min}^{\rm DMRG}=-13.111355758603077$, obtained with a maximum bond dimension of 200.
To further assess the accuracy of the eigenstates, we calculate the energy variance,
$\sigma_\ell^2=\langle\hat{\cal H}_N^2\rangle_\ell-\langle\hat{\cal H}_N\rangle_\ell^2$, 
which vanishes for exact eigenstates and thus provides a self-validating measure of accuracy. 
Figure~\ref{f2}(a) in Appendix~\ref{app:var} shows the variances of the lowest 1000 states for system sizes up to $N=60$. 
We find that $\sigma_\ell^2/(N-1-\log_2D)\lesssim 10^{-2}$, and falls below $10^{-6}$ for the lowest-energy manifolds. 
For weakly correlated local contributions following the law of large numbers, 
the variance would generally be expected to grow linearly with $N$. 
The $\log_2D$ correction, which is itself of order $N$, moderates this growth by a few factors. 
Remarkably, the ground-state accuracy remains high even for large systems, with $\sigma_\ell^2/N\lesssim 10^{-6}$,
 whereas the variances increase for higher excited states. 
\par
The density of states (DOS) $g(E,S_{\text{tot}},D)$ is obtained by counting the number of eigenstates $E_n$ 
within the range $E-\frac{\Delta E}{2}\leq E_n \leq E+\frac{\Delta E}{2}$ with $\Delta E=0.01$, 
for different total spin $S_{\text{tot}}$ sectors. 
Since the artifact of keeping $D$ by orders of magnitude smaller may not be neglected, 
we perform a scaling analysis in terms of $D$ (see Appendix~\ref{app:finiteD}); 
We smooth out the data using kernel ridge regression \cite{Hoerl1970,Hofmann2008} method, 
(e.g. the solid line of Fig.~\ref{f3}(a))
for a series of $g(E,S_{\text{tot}},D)$ in the range of $D=2^9-2^{13}$, and 
find that $g$ at each energy sector scales precisely linearly with $\log_2D$. 
The results of taking $D\rightarrow 2^{N-1}$, which is the ideal full ED limit without branching, are shown in Fig.~\ref{f3}(b). To test the validity of scaling, we compare the $N=20$ DOS after scaling with the exact full ED results in Fig.~\ref{f3}(c), 
finding that the peak height differs at most by a few percent. 
\par
The lowest and highest-energy parts of DOS in Fig.~\ref{f3}(b) inset show very different behavior; 
the low-energy spectrum is sparse, 
which originates from the des Cloizeaux-Pearson mode \cite{desCloizeaux1962} that develops linearly, accompanying the spinon continuum. 
The high-energy part has a smooth and dense DOS, corresponding to the $-S^z$ magnon excitation from the ferromagnetic fully polarized state, for which the quadratic dispersion is responsible. 
Although these physical pictures are established, how they may appear within the entire DOS was unclarified. 
Here, we find that the profile of the DOS is reproduced by the single analytic function, 
\begin{align}
g(E)&=C(E-E_{\text{min}})^{\alpha N} (E_{\text{max}}-E)^{\beta N},
\label{eq:ge}
\end{align} 
with $\alpha,\beta=0.286,0.143$, where $E_{\text{min}}$ and $E_{\text{max}}$ are the lowest and the highest energy and $C$ 
is a normalization factor 
\footnote{$C=\frac{2^N}{(E_{\max}-E_{\min})^{\alpha N + \beta N + 1} }\frac{\Gamma(\alpha N + \beta N + 2)}{\Gamma(\alpha N +1) \Gamma(\beta N +1)}$} 
(see the solid line in Fig.~\ref{f3}(a)). 
This form indicates that the entropy $s(\epsilon)=\frac{1}{N}\ln g(E)$ is dominated by the sum of low and high energy 
contributions; the low-energy part is from the linear excitations with a spinon continuum, 
$\varepsilon_{k}= (\pi/2) \sin k$ \cite{Yamada1969}, 
featuring particle-hole pairs, which is expected to yield $\alpha'=0.39$. 
The higher energy magnon excitations from the ferromagnetic state are described by the hard-core bosons with $\beta'=0.26$. 
We expect that the interactions between these particles, not included in the effective theories, 
may suppress these exponents to the observed values, 
where $\alpha=2\beta$ indicates twice as large the entropy for spinons against magnons. 
\par
{\it Thermodynamic quantities.} 
The temperature $T$ dependent specific heat $C(T)$ and susceptibility $\chi(T)$ are derived from our $g(E)$ after the $D$ scaling 
based on the $N=30$ data. 
Figure~\ref{f4} shows the results in comparison with those from the time-evolving block decimation (TEBD) \cite{Vidal2003-2,Vidal2007-2} and thermal pure quantum (TPQ) methods \cite{Sugiura2013}, 
where we find almost perfect agreement within a few percent, except for $\chi$ at around $T\sim 0.5-1$, 
which is difficult even between TEBD and TPQ that directly target the single finite temperature wave function. 
We also show the exact solution of the $N=\infty$ result 
obtained by the quantum transfer matrix method \cite{Klumper1998,Klumper2000}, 
where we find that even at $N=30$ there is a substantial finite-size effect at $T\lesssim 0.8$.
\par
{\it Real-time dynamics.} 
Our full-spectrum approach enables real-time evolution of arbitrary initial states over arbitrarily long times, 
provided that the initial state is accurately represented within the truncated $D$-dimensional space. 
Standard time-evolution methods, including time-dependent DMRG~\cite{Feiguin2004}, TEBD~\cite{Vidal2003-2,Vidal2007-2}, 
time-dependent variational principle (TDVP)~\cite{Haegeman2011,Haegeman2016}, and other tensor-network methods~\cite{Banuls2009,Banuls2022}, 
are generally limited to $t\lesssim 10$--$20$ in units of the inverse energy scale. 
Krylov-subspace methods~\cite{Maceira2025,Park1986,Hochbruck1997} typically reach times up to $t\lesssim 100$.
\par
We calculate the spectral form factor (SFF), $|\langle\Psi(0)|\Psi(t)\rangle|^2$, using an initial state that equally superposes all basis states in the $S^z_{\rm tot}=0$ sector:
$|\Psi(0)\rangle=\Lambda_0^{-1/2}\sum_{\alpha=1}^{\Lambda_0}|\alpha\rangle$,
where $\Lambda_0=\binom{N}{N/2}$. Figure~\ref{f5}(b) shows the SFF for $N=30$, obtained using the $D$-extrapolated DOS. Previous studies for $N=18$~\cite{Lezama2021} reported a weak dip-ramp structure well below the Heisenberg time ($t_{\rm H}\sim10^4$), followed by a plateau around $t\sim10^2$; the dip-ramp becomes more pronounced in the presence of randomness.
\par
To assess the accuracy, Figs.~\ref{f5}(c) and \ref{f5}(d) compare the exact SFF for $N=20$ with the CPMPS 
result after finite-$D$ extrapolation. 
Both show qualitatively similar behavior, although the CPMPS result exhibits a smoother ramp and reaches quasi-periodic dynamics 
at later times. This difference likely reflects insufficient data for reliable extrapolation, 
as the number of data points is only about $1/2^{10}\approx1/1000$ of that for $N=30$. 
We also calculate the finite-$D$ SFF directly from the full set of eigenstates (Fig.~\ref{f5}(a)). 
The dip-ramp structure becomes more pronounced with increasing $D$, suggesting that it originates from correlations between levels belonging to different branches, which are better captured by the $D$ extrapolation. 
\par
{\it Conclusion.} 
Using the present projection-based iterative diagonalization, we obtain the density of states (DOS) of a spin-$1/2$ Heisenberg chain at a system size beyond the reach of conventional exact diagonalization on current computers. 
In classical statistical mechanics, histogram-based Monte Carlo methods are well established for sampling the DOS, 
enabling the calculation of thermodynamic properties and the study of first-order phase transitions~\cite{Wang2001,Wang2001-2}. Our approach may provide a quantum counterpart to these methods. 
Originally developed to obtain exact solutions of frustration-free models~\cite{Saito2024,Saito2025}, the CPMPS framework is naturally extended here to approximate the full many-body spectrum. 
This extension exploits the projection-based organization of the Hilbert space to substantially reduce the computational cost.

{\it Acknowledgments.}
The work is supported by JSPS KAKENHI Grants No. JP26K00627, JP26H00635
JP21H05191, and JP21K03440 from the Ministry of Education, Science, Sports and Culture of Japan. H.S. is supported by the JSPS fellowship No. JP25KJ0762. 
The author thanks the Supercomputer Center, Institute for Solid State Physics, University of Tokyo for the use of System B.

\appendix

\begin{figure}[t]
    \centering
    \includegraphics[width=8.5cm]{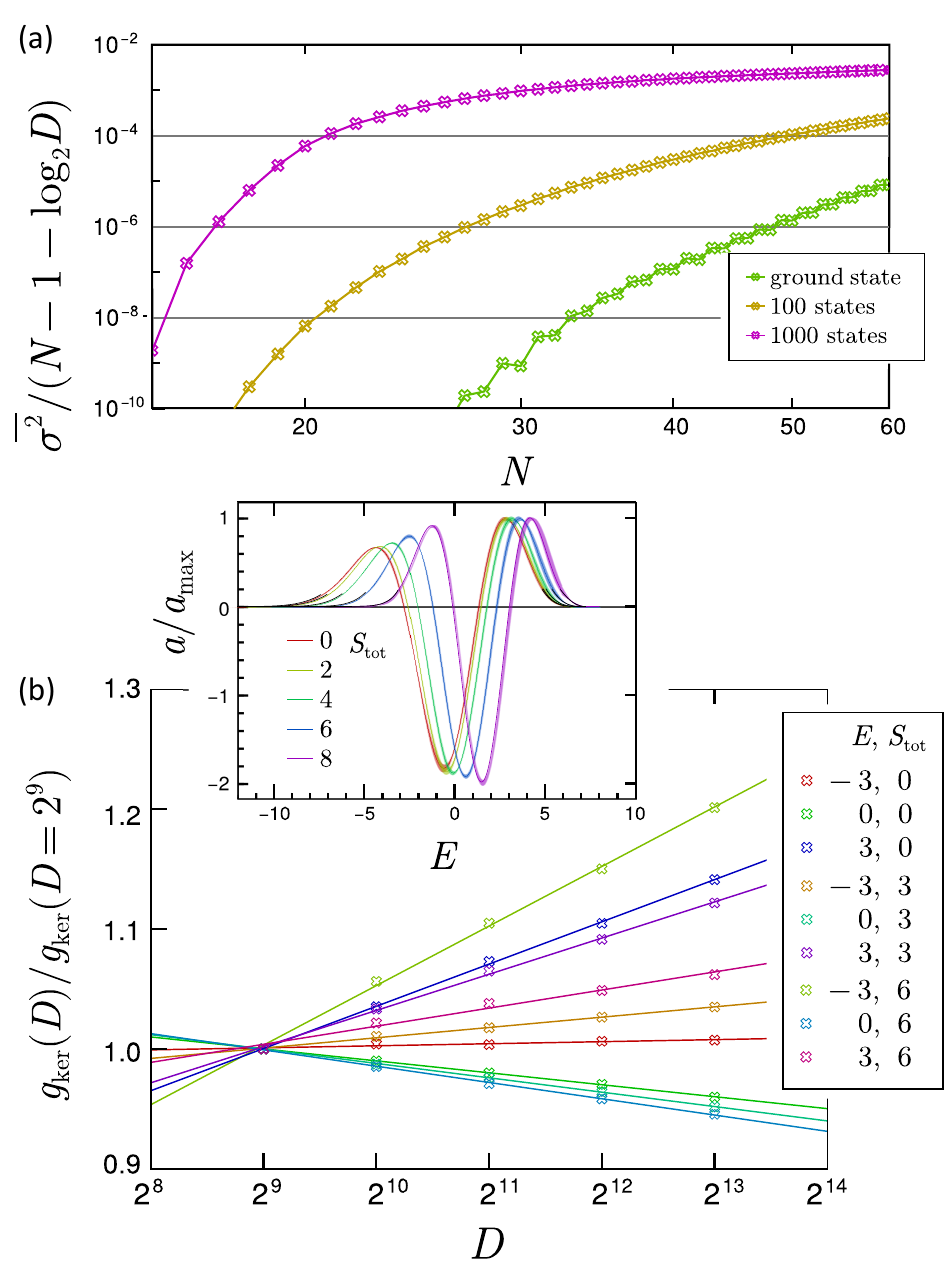}
    \caption{
        (a)The energy variance $\sigma^2_\ell=\langle \hat{\cal H}_N^2 \rangle_\ell-\langle \hat{\cal H}_N\rangle^2_\ell$ , 
        averaged over the 1, 100, and 1000 lowest-energy eigenstates at the lowest-energy branch for the spin-1/2 antiferromagnetic Heisenberg chain for $D=8192$. 
        (b) $g_{\text{ker}}(D)$ rescaled by $g_{\text{ker}}(D=2^9)$ for several $D$ at fixed $E$ and $S_{\text{tot}}$ for $N=30$.
        The lines show the fittings $g_{\text{ker}}=a \log_2 D + b$.
        The inset shows the slope $a$ rescaled by $a_{\max} =\max_{E} a$ at fixed $S_{\text{tot}}$.
        The error bar in the vertical direction shows its standard deviation $\Delta a/a_{\max}$.
        The black line shows the fitting $a=\xi_1 |E-E_0|^{\xi_2}$ with $E_0=E_{\min}$ or $E_{\max}$. 
 }
    \label{f2}
\end{figure}

\section{Energy variance}
\label{app:var}
Figure~\ref{f2}(a) shows the energy variance averaged over the 1, 100, and 1000 lowest energy states of the lowest-energy branch scaled by $N-1-\log_2 D$ of the spin-1/2 antiferromagnetic Heisenberg model with $D=2^{13}$.
As already mentioned in the main text, the energy variance for the ground state shows $\sigma_\ell^2/(N-1-\log_2D)\lesssim 10^{-6}$ for $N\lesssim 50$, which means that the ground state has high accuracy.
The higher excited states have larger variance.
\par

\section{finite D scaling}
\label{app:finiteD}
Figure~\ref{f2}(b) shows the DOS smoothened by the kernel ridge regression $g_{\text{ker}}(D)$ rescaled by $g_{\text{ker}}(D=2^9)$ for several $D$ at fixed $E$ and $S_{\text{tot}}$.
The data are on the line $g_{\text{ker}}=a \log_2 D + b$, where the slope $a$ and its standard deviation $\Delta a$ rescaled by $a_{\max} =\max_{E} a$ are shown in the inset.
In the intermediate energy region, $|\Delta a/ a|$ is substantially small, while in the low- and high-energy region, $|\Delta a /a|$ is comparatively large.
For the latter case, we fit it with the polynomial function, $a=\xi_1 |E-E_0|^{\xi_2}$ with the minimum or maximum energy $E_0=E_{\min}$ and $E_{\max}$, respectively.
Taking $D\rightarrow 2^{N-1}$, we obtain the density of states shown in Fig.~\ref{f3}(a).

\bibliography{fulled_ref}

\end{document}